\documentclass[12pt]{amsart}
\usepackage{a4wide}
\usepackage{url}
\usepackage{hyperref}
\usepackage{amsrefs}
\usepackage{amsthm}
\usepackage{float}
\usepackage{amsmath, amssymb, mathtools}
\usepackage{graphicx}
\usepackage{subcaption}

\newtheorem*{theorem*}{Theorem}

\theoremstyle{definition}

\theoremstyle{remark}

\numberwithin{equation}{section}

\title[Discrete surfaces from MOFs]{Recognizing discrete surfaces from\\organic frameworks via rotation systems}
\author{Hao Chen}
\address{Institute of Mathematical Sciences, ShanghaiTech University, 201210 Shanghai, China.}
\email{chenhao5@shanghaitech.edu.cn}
\author{Haomin Wang}

\begin{document}

\begin{abstract}
	Organic frameworks (e.g.\ MOFs and COFs) in reticular chemistry can be
	mathematically modelled as graphs in 3D Euclidean space.  These frameworks
	are closely related to periodic surfaces: many crystalline frameworks
	resemble discrete surfaces, and a vast collection of frameworks has been
	enumerated via tilings on surfaces.  Here we address the converse problem:
	how can we recognize a discrete surface from a given framework?  Our primary
	tool is the rotation system from topological graph theory, which provides a
	combinatorial description of a 2-cell embedding of a graph into an orientable
	surface.  We focus on locally planar frameworks and introduce an algorithmic
	approach to determine their rotation systems.  Surprisingly, our experiments
	reconstructed surfaces without self-intersection for a vast majority of
	suitable frameworks in the RCSR database.  This demonstrates that the
	rotation system serves as an effective bridge between reticular chemistry and
	surface geometry.
\end{abstract}

\maketitle

\section{Introduction}

\begin{figure}[hbt]
  \centering
  \includegraphics[width=0.7\textwidth]{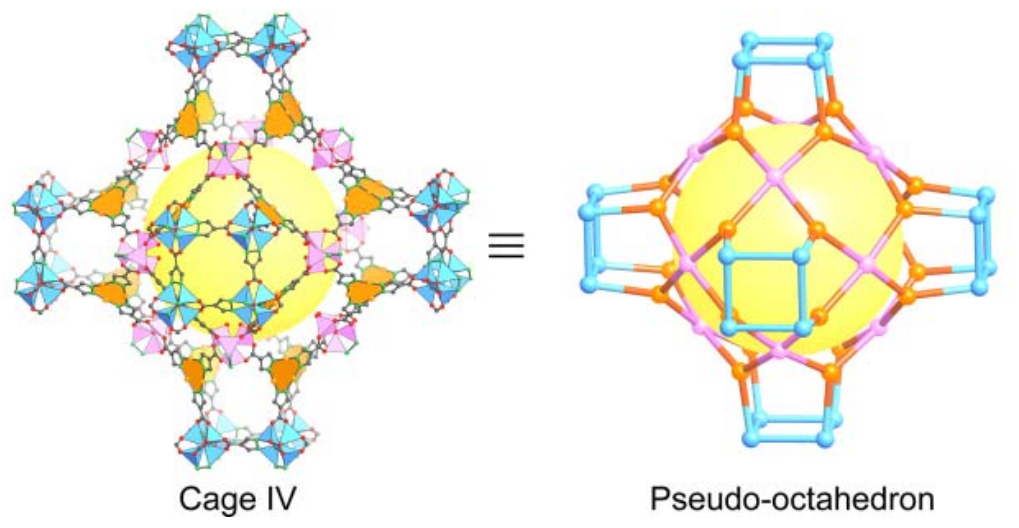}
  \caption{
    MOFs (left) modeled as a graph (right) in the 3D Euclidean
    space.~\cite{yaghi2019reticular}.
  } \label{fig:mofnework}
\end{figure}

Organic frameworks (e.g. MOFs and COFs) are crystalline porous networks
composed of molecular clusters joined by organic
linkers~\cite{yaghi2019reticular}. They are naturally modelled as periodic
networks in 3D Euclidean space, where vertices represent molecular clusters and
edges represent linkers, as illustrated in Fig.~\ref{fig:mofnework}.  We refer
the reader to~\cite{yaghi2019reticular} for general references on organic
frameworks. Due to their high specific surface areas, density of catalytic
sites, and compositional modularity, organic frameworks have become benchmarks
in catalysis, drug delivery, gas storage, separation, energy storage, and
sensing, among other areas~\cites{furukawa2013chemistry, horcajada2010metal,
lee2009metal, li2012metal, li2017metal}. Their importance was recently
highlighted by the 2025 Nobel Prize in Chemistry.

\begin{figure}[hbt]
  \centering
  \includegraphics[width=0.3\textwidth]{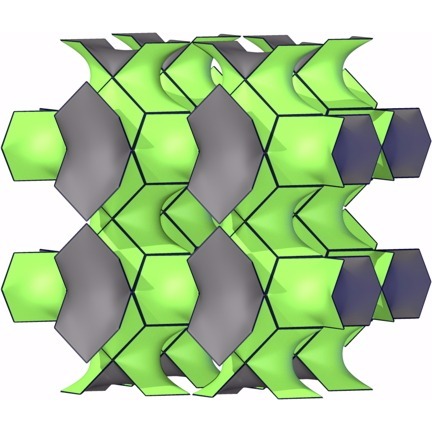}
  \includegraphics[width=0.3\textwidth]{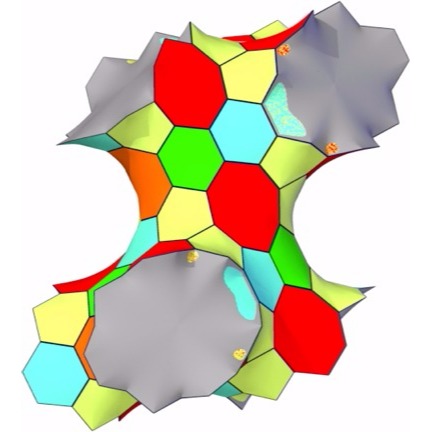}
  \includegraphics[width=0.3\textwidth]{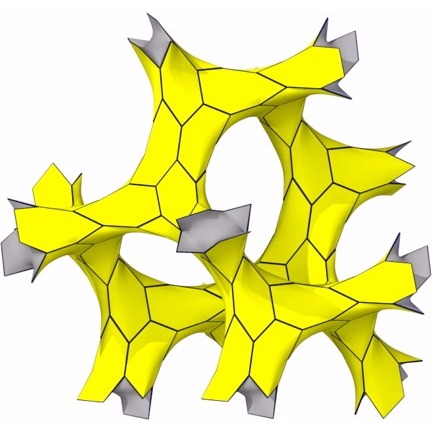}
  \caption{
  	Left: \texttt{pto} network (black lines) embedded in Schwarz' P surface.
  	Middle: \texttt{hha} network embedded in Schwarz' D surface. Right:
  	\texttt{kgh} embedded into a (CMC) Gyroid surface.  All figures from the
  	RCSR website~\cite{okeeffe2008reticular}.  To compare with
  	Figure~\ref{fig:gdp}.
	} \label{fig:rcsr}
\end{figure}

Interestingly, many organic frameworks resemble discrete surfaces. For example,
the \texttt{pto}, \texttt{hha}, and \texttt{kgh} nets can be visually
interpreted as discrete versions of Schwarz's primitive (P), diamond (D),
and Schoen's Gyroid (G) surfaces, respectively (see
Fig.~\ref{fig:rcsr}). Consequently, several attempts have been made to
explore the relationship between organic frameworks and surfaces.

\begin{itemize}
	\item The Reticular Chemistry Structure Resource
		(RCSR)~\cite{okeeffe2008reticular} employs ``\emph{natural tiling},'' which
		visualizes networks by adding faces bounded by "strong rings." This method
		produces tilings of the Euclidean space that often --- though not always
		--- give hint at underlying discrete surfaces.

	\item The project of Euclidean Patterns In Non-Euclidean Tilings
		(EPINET)~\cite{delgado2015periodic} seeks to enumerate periodic networks
		via tilings on periodic surfaces. More specifically, they map 2D hyperbolic
		tilings onto periodic surfaces and extract the resulting graph as a 3D
		network. This provides a powerful method for generating periodic nets,
		particularly those related to triply periodic minimal surfaces (TPMSs).
\end{itemize}

Neither approach is universally successful. Notably, EPINET cannot produce
\texttt{srs} and \texttt{dia} networks, two of the most significant nets in
the field. This is perhaps unsurprising; since any graph can be embedded in 3D
Euclidean space, there is no \emph{a priori} reason to expect an arbitrary
periodic framework to originate from a surface.

Nevertheless, embedding an organic framework into a periodic surface is a
tempting goal. Success in this direction would not only aid in the
visualization and geometric understanding of the structure but might also offer
insights into the formation mechanisms, self-organization, and energetic
stability of organic frameworks.

\medskip

The purpose of this paper is to propose a systematic way to determine if an
organic framework can be embedded into a surface without prior assumptions. Our
primary tool is the \emph{rotation system} from topological graph theory, an
established method for embedding graphs into compact oriented surfaces. A
rotation system is a triple $(H,\iota,\rho)$, where $H$ is the set of
\emph{half-edges} (or darts), and $\iota$ and $\rho$ are permutations on $H$.
Here, $\iota$ is an involution, and the group generated by $\iota$ and $\rho$
acts transitively on $H$~\cite{mohar2001graphs}.

If a graph is already embedded in an oriented compact surface, we obtain a
rotation system where $\iota$ maps a half-edge to the opposite half-edge on the
same edge, and $\rho$ maps a half-edge to the next half-edge around the same
vertex in the clockwise direction. Conversely, any rotation system
$(H,\iota,\rho)$ defines a graph and its $2$-cell embedding into an oriented
compact surface: vertices correspond to the orbits of $\rho$, edges to the
orbits of $\iota$, and faces to the orbits of $\rho\circ\iota$.

For an organic framework, the positions of vertices and edges are known; thus,
the set $H$ and permutation $\iota$ are given. To define the embedding, we must
specify the rotation $\rho$ around each vertex. This choice is not unique,
and different choices lead to different surfaces. When visualized using the
given vertex coordinates, most choices of $\rho$ result in chaotic images with
numerous self-intersections.  We hope to propose a conventional choice for
$\rho$ that embeds the network into an oriented periodic surface without
self-intersections across a large number of cases.

For this purpose, we focus on "coplanar" networks, where the edges incident
to a vertex lie approximately in a plane. This leaves only two reasonable local
choices for $\rho$ at each vertex. We then use a traversal algorithm (e.g.,
DFS) to unify these local choices under a natural "acute-angle assumption,"
thereby determining a unique rotation system.

\medskip

We applied this approach to networks from the RCSR database. Surprisingly, for
coplanar networks satisfying the acute-angle assumption, the success rate was
much higher than expected. A major cause of failure occurs when face cycles are
homologically non-trivial in the 3D torus, as seen in the \texttt{srs} network.
We then propose an alternative visualization by drawing these faces as
half-helicoids instead of disks. With this adjustment, the results were even
more striking:  A vast majority of the networks results in a periodic surface
without self-intersection; even the \texttt{srs} network yielded a clean,
successful representation.

All our programs, data, and resulting periodic surfaces (in the STL format) are
available at \url{https://github.com/Dr-How/EmbedMOF}.

Our experiments demonstrate the power of the rotation system approach. Future
applications may benefit from using chemical information to guide the choice of
$\rho$, necessitating interdisciplinary collaboration between surface geometry
and reticular chemistry. Nonetheless, the high success rate strongly
contradicts our initial intuition, suggesting either a significant bias in the
RCSR database or a hidden law of nature in reticular chemistry yet to be
discovered.

\medskip

\textbf{Acknowledgement}. The authors thank Yuebiao Zhang, Stephen Hyde, and
Gerd Schröder-Turk for very helpful discussions.

\section{Method}

\subsection{Rotation system}

A \emph{graph} $G(V,E)$ consists of a set $V$ of \emph{vertices} and a set $E$
of $2$-subsets of $V$ (termed \emph{edges}).  An \emph{embedding} of the graph
$G$ in a surface $S$ maps vertices to points on $S$ and edges to curves whose
end points correspond to end vertices of the edge, provided that the curves
have disjoint interiors.  The connected components of the complement of the
graph embedding are called \emph{faces}.  A \emph{$2$-cell embedding} is an
embedding for which every face is homeomorphic to an open disk.

An incident pair $h = (v,e)$ of a vertex $v$ and an edge $e$ is called a
\emph{half-edge}.  Alternatively, one can see $h$ as an oriented edge with $v$
as the starting vertex.  Given an embedding of $G(V,E)$ in an oriented surface
$S$, we define two natural permutations on the set $H$ of half-edges: The
rotation $\rho$, which maps each half-edge to the next half-edge around the
same vertex in the counter-clockwise direction, and the involution $\iota$,
which maps each half-edge to the opposite half-edge on the same edge.  If the
graph is connected, then the group generated by $\rho$ and $\iota$ acts
transitively on $H$.  If the embedding is a $2$-cell embedding, then the
boundary of each face corresponds to an orbit of $\rho\circ\iota$.

Conversely, consider an abstract set $H$ of half-edges together with two
permutations $\rho$ and $\iota$ on $H$, where $\iota$ is an involution
($\iota^2=1$) and the group generated by $\rho$ and $\iota$ acts transitively
on $H$.  The triple $(H, \iota, \rho)$ is called a \emph{rotation system} and
defines a graph $G$ whose vertices are the orbits of $\rho$, and edges are the
orbits of $\iota$.  Moreover, it recovers a $2$-cell embedding of $G$ in an
oriented compact surface $S$, where the faces are the orbits of $\rho \circ
\iota$.  To construct this surface, one associates a polygon to every face
(orbit of $\rho \circ \iota$) and glue their boundaries according to the
matching pattern given by $\iota$.  We refer the readers
to~\cite{mohar2001graphs} for general reference about rotation systems.

\begin{figure}[hbt]
  \centering
  \raisebox{0.5\height}{
  	\includegraphics[width=0.3\textwidth]{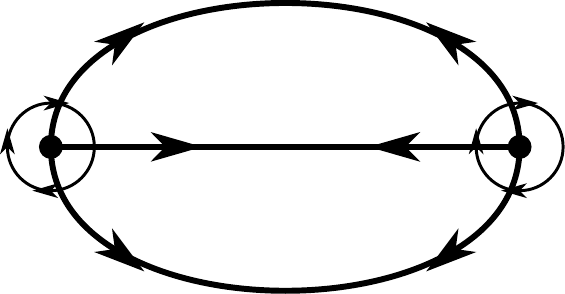}
	}
  \includegraphics[width=0.6\textwidth]{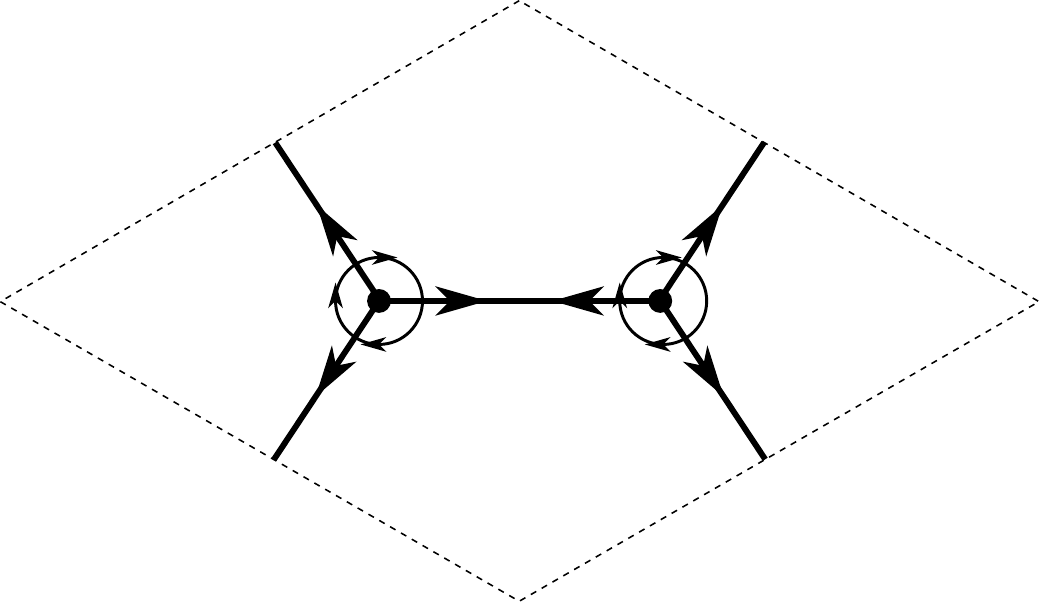}
  \caption{
    The same graph with two vertices and three edges with different rotation
    system is embedded in the sphere (left) and the torus (right).
  } \label{fig:sph-tor}
\end{figure}

Note that for a given combinatorial graph (e.g.\ skeleton of a MOF), the
half-edges $H$ and the involution $\iota$ are fixed.  The surface is then
determined entirely by specifying the rotation $\rho$.  Different choices of
$\rho$ will give different surfaces.  For example, Figure~\ref{fig:sph-tor}
illustrates the same graph with two different rotations, one embeds the graph
in the sphere and the other in the torus.

\subsection{Conditions}

Topologically, there is no inherent restriction on the choice of the rotation
$\rho$.  But in reticular chemistry, the spatial coordinates of the vertices
are usually given, imposing geometric constraints.  As a consequence, for most
choices of the rotations, the resulting surface will exhibit self-intersections
(i.e., not properly embedded).  For certain networks, there might be no choice
of $\rho$ that yields an embedded surface.  This is a feature rather than of a
flaw: It is possible that some networks cannot be viewed as a discrete surface
in any meaningful sense.

We hope to propose a systematic approach to choose $\rho$ that works for a wide
range of networks and, where applicable, produces an oriented, embedded,
compact surface. For this purpose, we constrain our search using the following
two conditions:

\begin{description}
	\item[Coplanarity condition] We call a framework \emph{coplanar} if the edges
		around each vertex lie approximately in the same plane.  In this case, the
		plane can be treated as the tangent plane of the hypothesized surface.
		There are then two natural choices for $\rho$ around each vertex,
		corresponding to the two possible orientations of the tangent plane.

	\item[Acute-angle condition] We require that the positive normal directions
		at adjacent vertices form an acute angle. This suggests that the local
		orientations at each vertex are compatible.
\end{description}

As the current paper represents a first attempt at applying the rotation-system
approach, we restrict our focus to coplanar networks where a rotation system
satisfying the acute-angle condition exists.  This does not imply that the
method is limited to such cases; non-coplanar networks may still possess
rotations that produce elegant surfaces, a possibility we leave for future
investigation.

\subsection{Homologically non-trivial face cycles}

Given a periodic graph $\tilde G$ in 3D Euclidean space, our workflow is as
follows
\begin{enumerate}
	\item Quotient out the lattice translations to obtain a graph $G$ embedded in
		$\mathbb{T}^3$;
	\item Apply the rotation system approach to obtain a $2$-cell embedding of
		$G$ in a compact oriented surface $S$;
	\item Lift $S$ back to the 3D Euclidean space to obtain an periodic surface
		$\tilde S$.
\end{enumerate}

A potential complication arises: while a face cycle of the $2$-cell embedding
of $G$ in $S$ is necessarily homologically trivial in $S$, it may be
homologically non-trivial in $\mathbb{T}^3$. Consequently, a face cycle derived
from the rotation system might not bound a simple disk in $\tilde S$. This is
precisely what occurs in the \texttt{srs} network.

We transform this challenge into a feature by visualizing non-trivial face
cycles as bounding half-helicoids rather than disks. This adjustment
significantly enhances the flexibility of the rotation-system approach. As
demonstrated in the following sections, many networks that were previously
unattainable as $2$-cell embeddings in projects like EPINET—including the
\texttt{srs} and \texttt{dia} networks—can now be successfully embedded into
periodic surfaces.

\section{Experiments and results}

We experimented the rotation system approach on the networks from the RCSR
database.  The RCSR website provides a Systre input file containing 2,741 3D
networks.  We remove 10 networks that are too large to proceed efficiently.
For the remaining networks, we first screen for coplanarity, determine their
rotation systems, and, if successful, visualize the resulting surface.  More
specifically, the workflow is as follows:

\subsection{Pretreatment and coplanarity}

We process the data for each network using the Systre software, which outputs
the positions of every vertex and the endpoints of every edge in the framework.
While the coordinates provided in the input file are used by default, we enable
the \texttt{-barycentric} option to ensure each vertex is positioned at the
barycentre of its neighbors. The resulting geometric information allows us to
recover the set of half-edges and the permutation $\iota$, thereby defining the
graph's combinatorics.

Next, we determine if a framework is coplanar. For each vertex $v$, we examine
the smallest singular value of the matrix composed of edge vectors originating
from $v$. If this value is smaller than a defined threshold, the incident edges
are considered to lie on the same plane. After identifying the coplanar
networks, we remove modified networks whose RCSR symbols end with \texttt{-a}
(augmented networks). These are excluded from the primary analysis because if a
coplanar network is successfully embedded, its augmented version is naturally
embedded as well.

Following this treatment, we obtained a list of 284 coplanar networks.

\subsection*{Determine the rotation}

Regarding the acute-angle condition, we first identify whether a framework
contains adjacent vertices with orthogonal "tangent planes." If such a vertex
pair exists, the acute-angle condition cannot be satisfied. In cases with an
excessive number of orthogonal adjacent pairs, there would be too many
reasonable choices for $\rho$, necessitating additional rules to determine a
rotation system.

We determine that, among the 284 coplanar networks, 207 do not have any
orthogonal adjacent vertex pair.

We then apply a Depth-First Search (DFS) traversal to determine the rotation
$\rho$ at each vertex. First, we assign a "normal" vector to each vertex that
minimizes the sum of squared inner products with neighboring edge vectors. This
vector is obtained via singular value decomposition as the right singular
vector corresponding to the minimum singular value. Then, starting from an
arbitrary root vertex, the DFS traverses the graph; whenever a vertex $v$ is
visited, we compute the angle between its normal vector and those of its
neighbors. If the angle is obtuse for a neighbor $u$ that has been previously
visited, we conclude that no rotation $\rho$ satisfies the acute-angle
condition. If the angle is obtuse and $u$ has not yet been visited, we simply
reverse the normal vector at $u$ and continue the traversal.

The DFS method succeeded for 150 of the 207 candidates. For the failed cases,
we applied the DFS method to the quotient graph within a $2\times 2\times 2$
macrocell, which resolved the acute-angle condition for an additional 30
networks.

\subsection*{Final visualization}

With rotation systems established for 180 networks, we compute the face cycles
and visualize the resulting faces. For each homologically trivial face cycle,
we introduce the barycentre $p$ of its vertices and render the triangles formed
by $p$ and the cycle edges; these triangles collectively form a disk
representing the face. However, many of the 180 networks contain homologically
non-trivial face cycles, which made visualization impossible and undermines the
utility of the rotation-system approach.

\begin{figure}[hbt]
  \centering \includegraphics[width=0.6\textwidth]{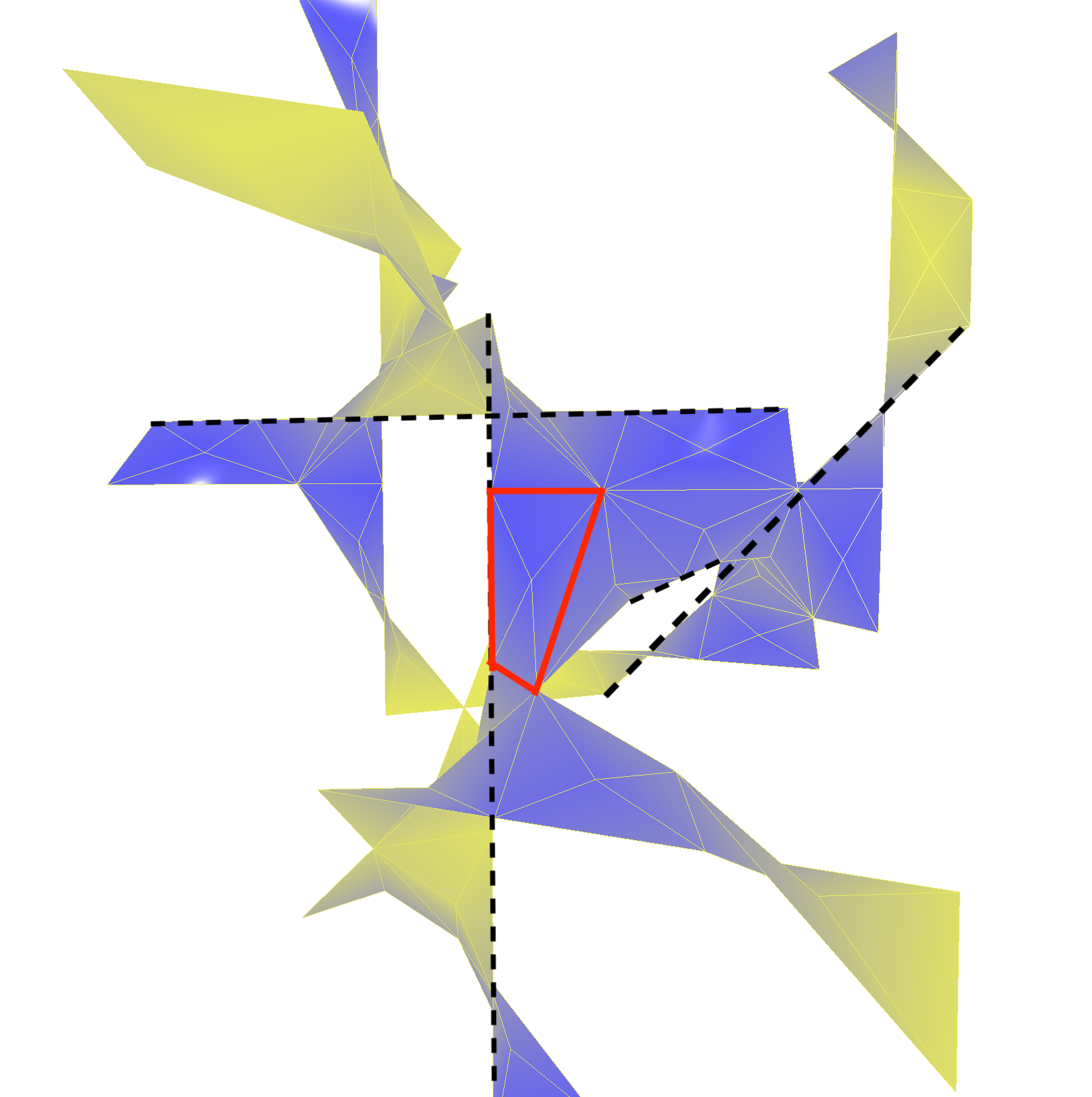}
  \caption{
  	In the discrete surfaces obtained from the \texttt{srs}, the faces are
  	represented as half-helicoids.  The dashed lines highlights some axis of
  	the half-helicoids, corresponding to $L$ in the main text.  The red
  	quadrangle is a face rendered by connecting the edge (on the right) to its
  	projection on $L$ (on the left).
	} \label{fig:srs}
\end{figure}

To address this, we propose the following adjustment: a homologically
non-trivial cycle must be homologous to a straight line segment $L$ in
$\mathbb{T}^3$. We select $L$ such that, on any plane orthogonal to $L$, the
projection of $L$ coincides with the barycenter of the projections of the face
cycle's vertices. The face is then rendered by connecting each edge to its
projection on $L$. The resulting face resembles a half-helicoid around the
segment $L$.  See Figure~\ref{fig:srs} for an example obtained from the
\texttt{srs} network.  We remark that this idea of using half-helicoids is
inspired by the recent construction of minimal surfaces by gluing
helicoids~\cite{chen2022helicoids}.

We visualized the surfaces for all 180 candidate networks. Surprisingly, with
the exception of only ten failure cases, the vast majority of the networks
resulted in periodic surfaces without self-intersection. This extremely low
failure rate strongly contradicts initial intuition and suggests either a bias
in the RCSR database or an undiscovered principle of reticular chemistry.

All our programs, data, and resulting periodic surfaces (in the STL format) are
available at \url{https://github.com/Dr-How/EmbedMOF}.

\section{Discussions}

\begin{figure}[hbt]
  \centering
  \includegraphics[height=0.3\textwidth]{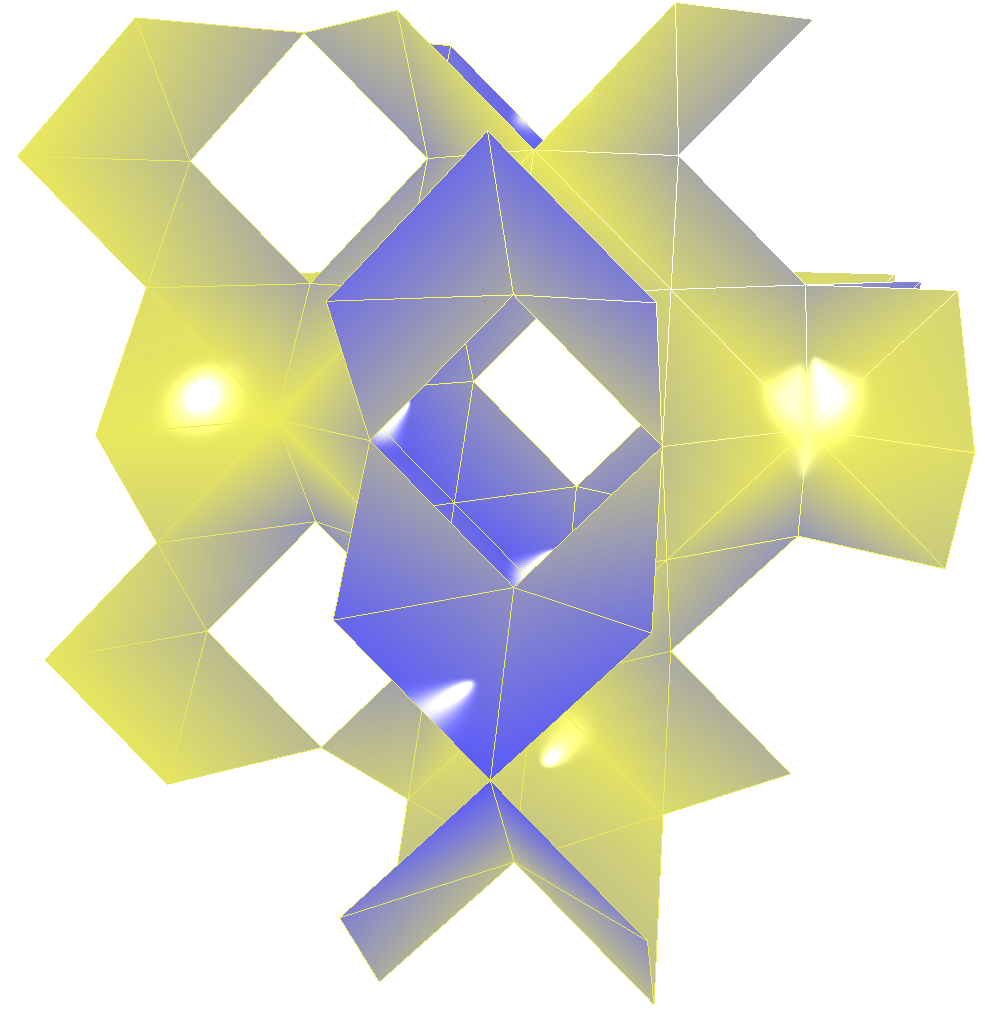}
  \includegraphics[height=0.3\textwidth]{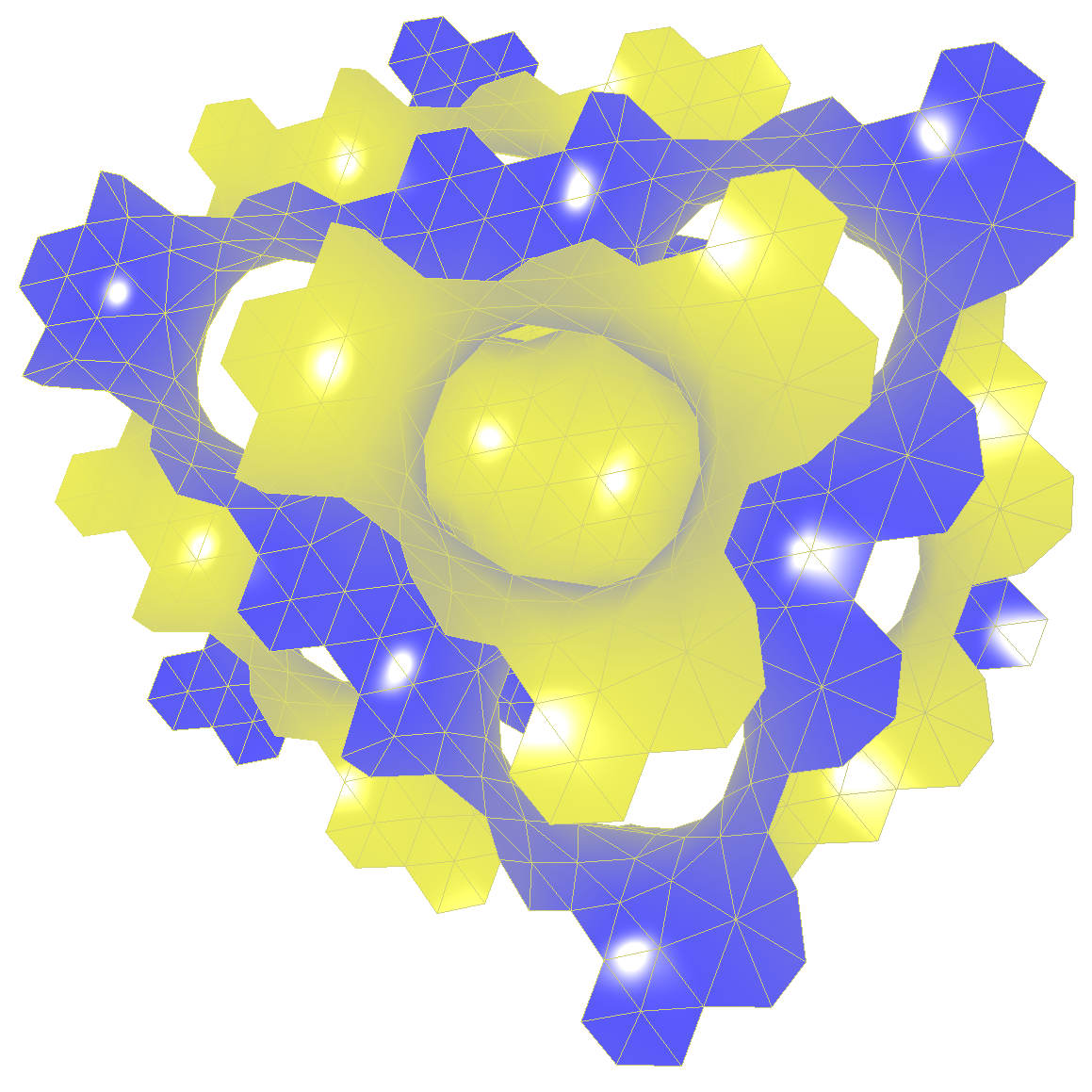}
  \includegraphics[height=0.3\textwidth]{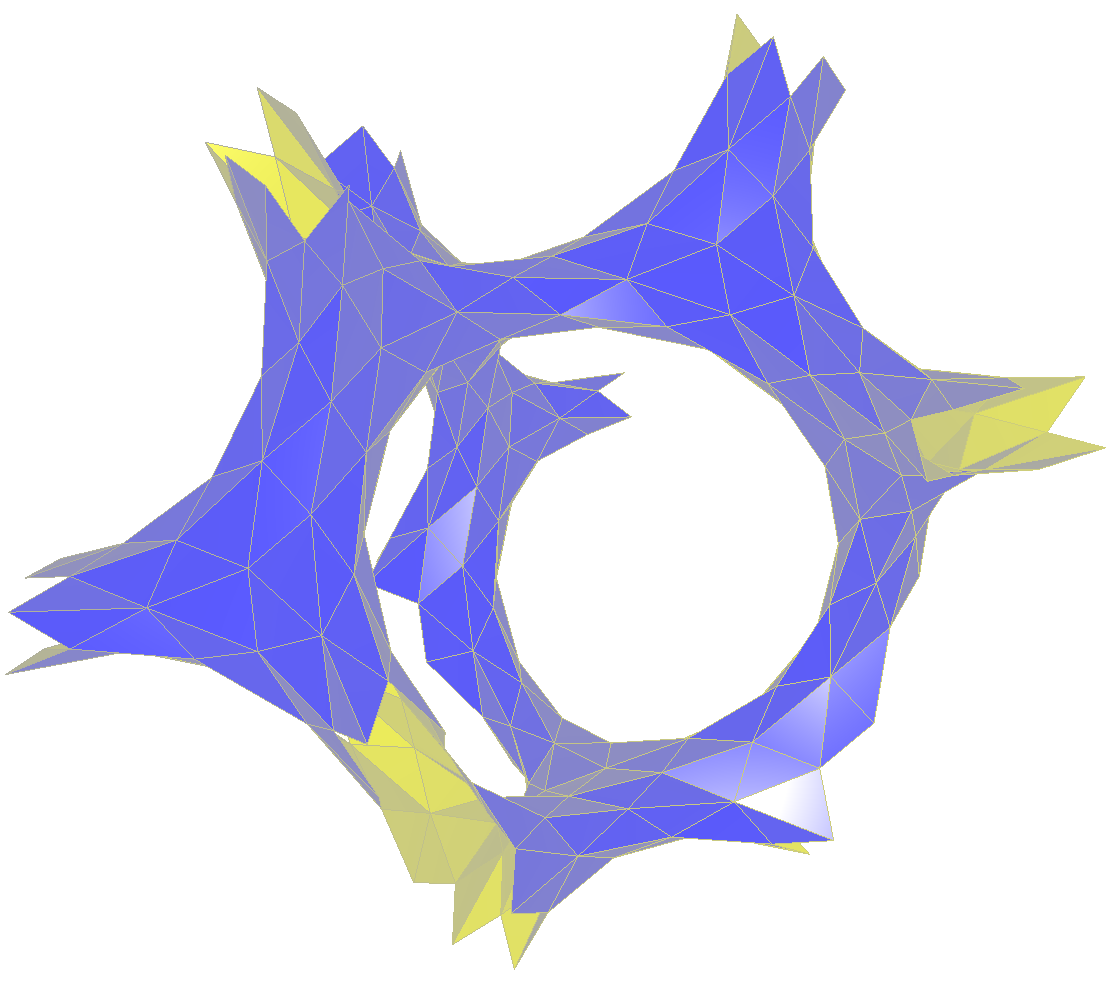}
  \caption{
  	The discrete surfaces obtained from the \texttt{pto} (left), \texttt{hha}
  	(middle), and \texttt{kgh} (right) networks resemble the P, D and G
  	surfaces, respectively.  To compare with Figure~\ref{fig:rcsr}.
	} \label{fig:gdp}
\end{figure}

\begin{figure}[hbt]
  \centering
  \includegraphics[width=0.3\textwidth]{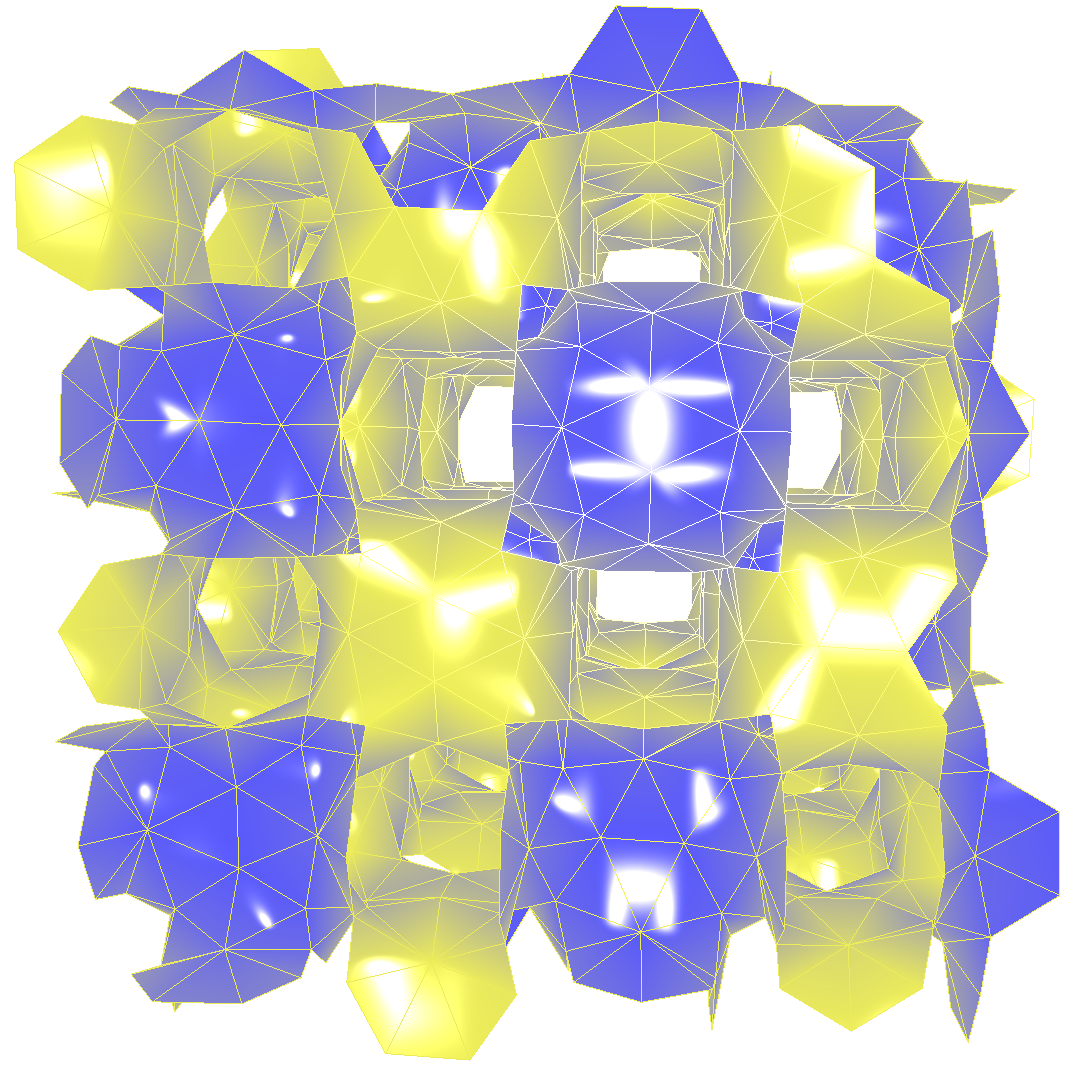}
  \includegraphics[width=0.3\textwidth]{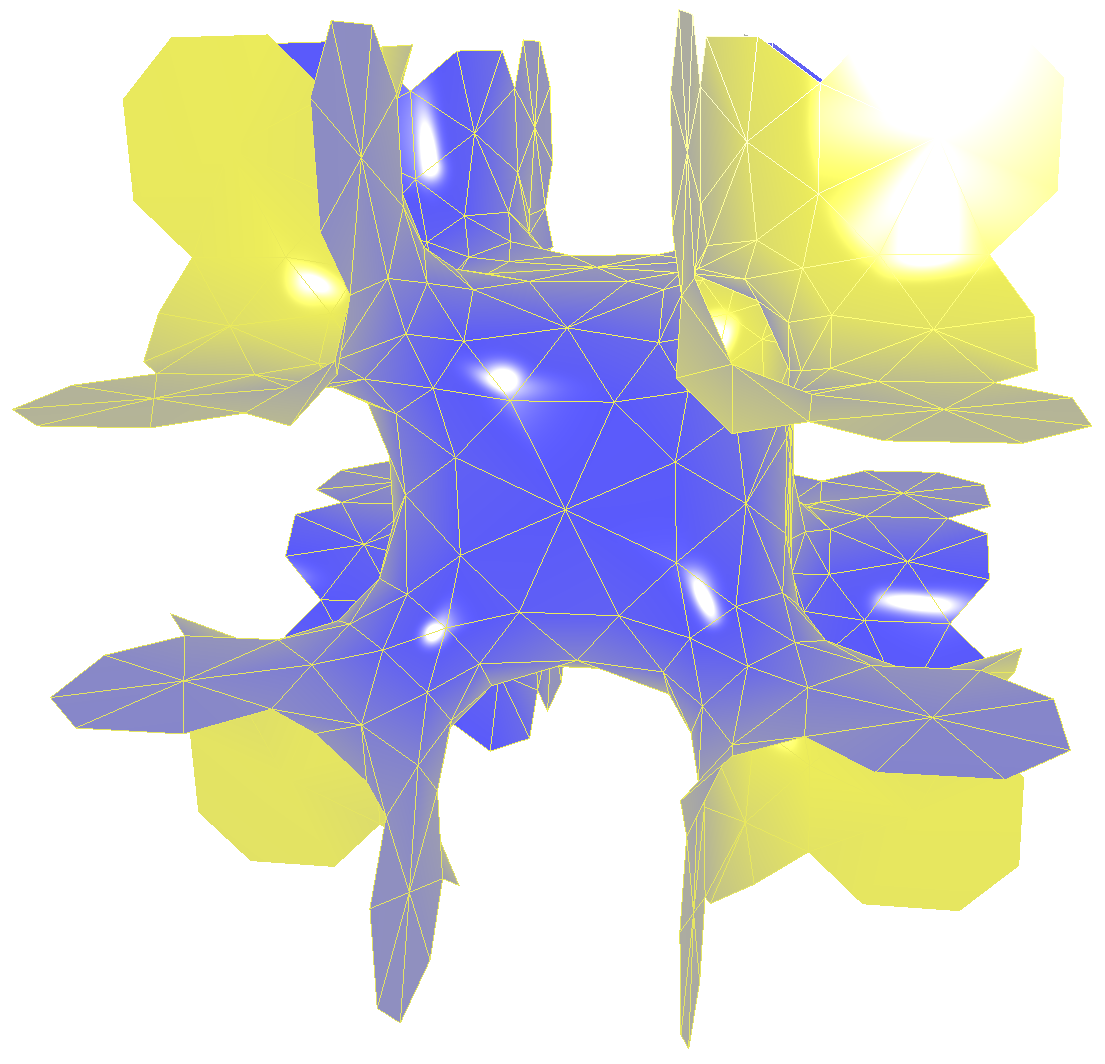}
  \includegraphics[width=0.3\textwidth]{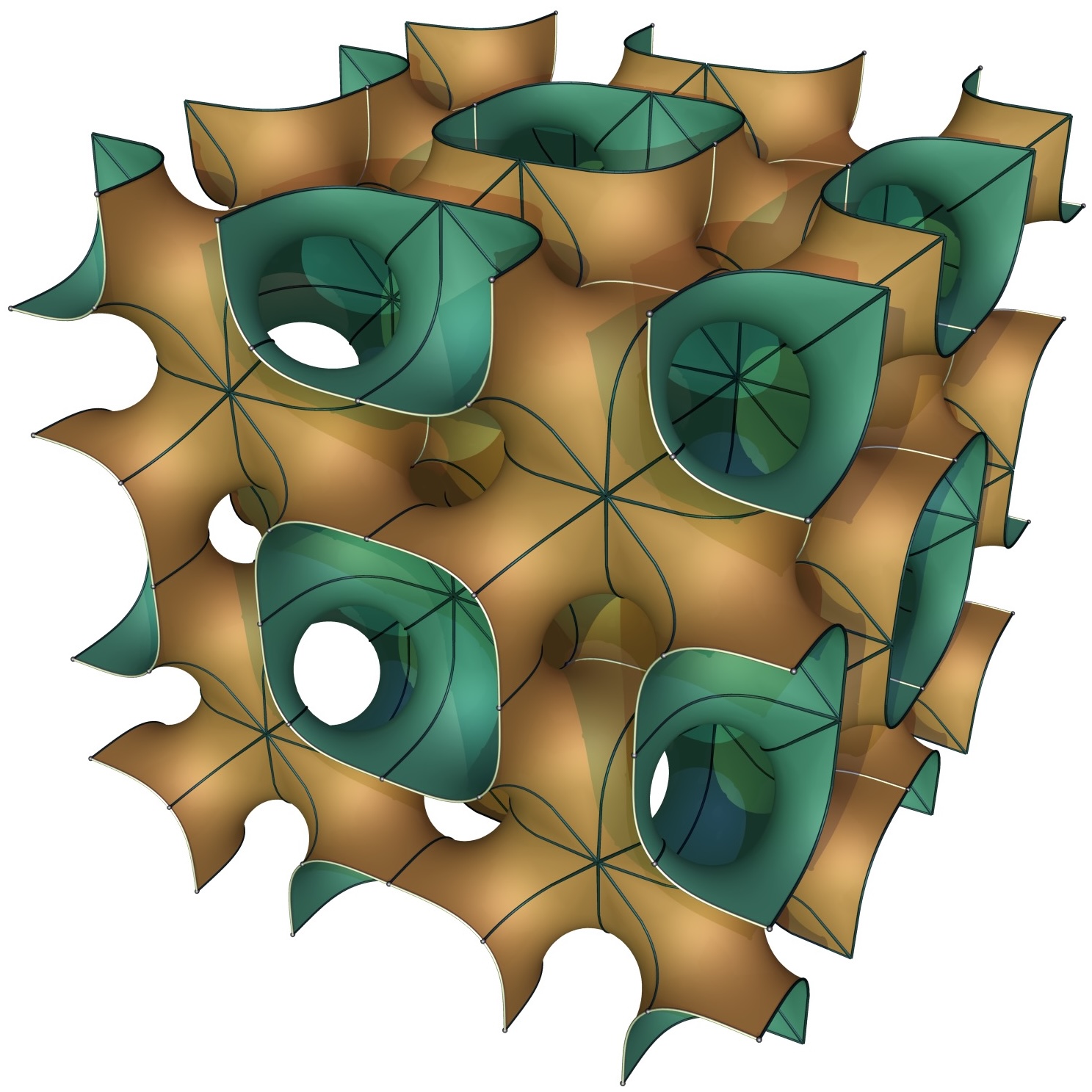}
  \caption{
  	The discrete surfaces obtained from the \texttt{bpw} (left) and
  	\texttt{hef} (middle) networks resemble the I-WP surface (right, obtained
  	from \url{minimalsurfaces.blog} \copyright Matthias Weber).
	} \label{fig:iwp}
\end{figure}

Among the 2-cell embeddings we obtained (with only homologically trivial face
cycles), the resulting surfaces are usually Schwarz' P, D or Schoen's G
surfaces, or their variations (see Figure~\ref{fig:gdp}), even though no prior
assumption on the surface was made.  We also recognize a few other surfaces.
For instance, the \texttt{bpw} and \texttt{hef} networks yield I-WP-like
surfaces, see Figure~\ref{fig:iwp}.  This would not be possible using the
existing surface-to-network approach (e.g.\ EPINET).

Among the 180 RCSR networks satisfying our coplanarity and acute-angle
conditions, no more than ten cases resulted in surfaces with
self-intersections. The extremely low failure rate strongly suggests that the
RCSR collection is far from an arbitrary ensemble of graphs. Instead, it hints
at the possibility of a hidden law in reticular chemistry that remains to be
formally elucidated.

Among the failure cases, we observed that the \texttt{gtk} and \texttt{gwe}
networks fail specifically due to the acute-angle condition. There exist
alternative choices for $\rho$ in these networks that yield properly embedded
surfaces but violate the acute-angle requirement. Similarly, several other
networks for which our algorithm failed to find a valid rotation system
nonetheless possess rotation systems that produce high-quality visualizations.
This suggests that the acute-angle condition, while a useful heuristic, may be
slightly overly restrictive. We attempted to reduce the precision of the
acute-angle identification in our program; while this salvaged some cases, it
also inadvertently included additional failed cases.

Future applications of the rotation-system approach could expand to include
non-coplanar networks containing numerous orthogonal adjacent vertex pairs.
Notably, if a coplanar network contains only a few such pairs—such that the
non-orthogonal vertices still induce a connected subgraph—traversal can be
performed on this subgraph, allowing our current approach to remain viable.

In reticular chemistry, non-coplanar vertices often exhibit symmetric
arrangements, such as those pointing toward the vertices of a tetrahedron,
octahedron, or cube. In these instances, multiple "normal vectors" may be
reasonably assigned to a single vertex. While one could exhaustively iterate
over all possible orientations to identify those yielding embedded surfaces,
this approach is computationally intensive. A more efficient alternative would
be to utilize chemical information—such as linker geometry or coordination
preferences—to guide the choice of the rotation $\rho$. Such an endeavor would
require interdisciplinary collaboration between reticular chemistry and surface
geometry.  The same argument applies in the case of many orthogonal adjacent
vertex pairs.

Finally, the flexibility of our approach could be enhanced by generalizing the
definition of a rotation system. By relaxing the requirement that the group
$\langle \rho, \iota \rangle$ acts transitively on $H$, we allow the group to
act transitively on its individual orbits. This generalization would result in
an embedding of the graph into the intersection of several oriented compact
surfaces (one for each orbit). Such a multi-surface representation would
provide a sophisticated tool for visualization and geometric understanding,
potentially offering deeper chemical insights into complex frameworks.

\bibliography{references.bib}

\end{document}